\documentclass[manuscript,screen,nonacm]{acmart}

\AtBeginDocument{%
  }

\setcopyright{none}

\usepackage{subcaption}
\usepackage[dvipsnames]{xcolor}
\usepackage{soul}
\usepackage{float}

\definecolor{lightblue}{RGB}{210, 230, 255}
\definecolor{softblue}{RGB}{80, 100, 160}

\newcommand{\bluehighlight}[1]{\sethlcolor{lightblue}\textcolor{softblue}{\hl{#1}}}

\begin{document}

\title{Designing and Evaluating Stagnation-aware Proactive LLM Agent in Group Brainstorming}

\author{Keru Wang}
\email{keru.wang@nyu.edu}
\affiliation{%
  \institution{New York University}
  \city{New York}
  \state{New York}
  \country{USA}}

\author{Pincun Liu}
\email{pl2253@nyu.edu}
\affiliation{%
  \institution{New York University}
  \city{New York}
  \state{New York}
  \country{USA}}

\author{Saining Xie}
\email{saining.xie@nyu.edu}
\affiliation{%
  \institution{New York University}
  \city{New York}
  \state{New York}
  \country{USA}}

\author{Ken Perlin}
\email{ken.perlin@gmail.com}
\affiliation{%
  \institution{New York University}
  \city{New York}
  \state{New York}
  \country{USA}}

\renewcommand{\shortauthors}{Wang et al.}

\begin{abstract}
Idea stagnation—where the flow, elaboration, and originality of ideas slow or halt—is a persistent challenge in group brainstorming, usually caused by stagnation knowledge gaps, cognitive fixation, and poor interaction dynamics. Recent advances in large language models (LLMs) have enabled conversational agents that can monitor ongoing collaboration and intervene with timely, context-aware support, showing promise for improving group ideation. However, it remains unclear how such agents can proactively detect and resolve emerging stagnation, and balance assistance with user agency.

In this work, we investigate the design and impact of a stagnation-aware proactive LLM agent for group brainstorming. We first conduct a formative study to identify key behavioral signals that characterize or indicate idea stagnation during collaborative ideation with reactive LLM agent available as baseline. Based on these findings, we prototype a proactive system featuring a multi-agent architecture that continuously monitors stagnation-related signals and delivers targeted interventions. We then evaluate this proactive system comparing to the reactive baseline, examining its effects on idea stagnation result, idea development, and user interaction.
Our results show that our stagnation-aware proactive agent can sustain ideation momentum and foster deeper, more diverse idea development. At the same time, they reveal a tension between effective intervention and user acceptance, highlighting challenges around timing and perceived control. We conclude with design implications for building stagnation-aware proactive agents that support collaborative creativity while respecting user agency.
\end{abstract}


\maketitle

\section{Introduction}

\textbf{\textit{Idea stagnation}} is a common challenge in group brainstorming, where the flow of new ideas slows or stops, and the quantity, elaboration, and originality of ideas diminish over time \cite{kohn_collaborative_2011,baruah2016role}.
This is often caused by \emph{knowledge gaps}, \emph{cognitive fixation}, and \emph{poor interaction dynamics}~\cite{parnes1961effects, Byron2012, stroebe2010beyond}. With the rapid advancement of large language models (LLMs) to process complex conversational information, LLM-powered conversational tools are increasingly being used in brainstorming to help with these problems~\cite{Wu_2025, bouschery_artificial_2024, kanetkar_exploring_2024, muller_group_nodate}. 

Prior research demonstrates that LLM agents effectively support collaboration by retrieving relevant information~\cite{jadon2024augmented}, structuring conversation content~\cite{chen2025meetmap, nomura2024towards, echoMind}, and evaluating current ideas~\cite{shaer2024toward}. By helping users organize and comprehend discussion flows, these tools show promise in bridging knowledge gaps. Proactive LLM agents extend these benefits by anticipating user needs and delivering timely, context-aware interventions without explicit requests~\cite{deng2025proactive, muller_group_nodate, houde_controlling_2025, liu2025proactive,nomura2024towards}. Unlike reactive support, which weakens when participants lack the initiative to seek help~\cite{Zhou2020reactive, Lee2023adaptive, Clark2022humanai}, proactive interventions specifically target cognitive fixation and interaction dynamics. These agents can introduce new perspectives~\cite{muller_group_nodate, houde_controlling_2025, Koch2019, shaer2024toward}, act as facilitators to balance participation~\cite{do2023err, fujita2020ai}, or even autonomously generate ideas~\cite{yang2025design}. However, While these findings suggest that proactive interventions can incidentally alleviate creative blocks, none explicitly focus on designing an agent designated to detect potential idea stagnation signals and resolve it. Consequently, the explicit effectiveness of a stagnation-targeted proactive agent compared to reactive baselines remains underexplored.

To address these gaps, we investigate the following research questions:

\begin{itemize} 
    \item \textbf{RQ1:} What behavioral signals characterize or lead to idea stagnation that even providing an reactive LLM agent cannot help? 
    \item \textbf{RQ2:} How can we prototype a stagnation-aware proactive agent? 
    \item \textbf{RQ3:} How does such stagnation-aware proactive agent influence overall creative productivity, idea development, and interaction dynamics compared to a reactive baseline? 
    \item \textbf{RQ4:} What design challenges arise in balancing effective proactive intervention with user acceptance? 
\end{itemize}

To address \textbf{RQ1}, we did a formative study with 18 participants (9 groups) using a standard \emph{reactive} LLM agent during brainstorming. We triangulated conversation logs with post-study interviews and drew on prior psychology literature that characterizes idea stagnation and its underlying causes. Through this analysis, we identified key behavioral signals that indicate and anticipate idea stagnation, and we pinpointed moments where reactive agent failed to help effectively. These findings informed a set of concrete design guidelines for proactive support.

Building on the formative study, we answered \textbf{RQ2} by defining a set of proactive agent behavior rules that monitor for stagnation signals and provide appropriate intervention. The system features a multi-agent architecture as a Discord chatbot: a \emph{Stagnation Detector} that detects stagnation-related behaviors in real-time, and a \emph{Message Generator} that formulates context-aware interventions.

To answer \textbf{RQ3}, we evaluated the proposed proactive system in a second user study by comparing brainstorming performance against a reactive baseline. Drawing on how psychological literature identify ideation stagnation, we assessed outcomes along multiple dimensions, including \emph{idea distribution over time}, \emph{idea quantity}, \emph{novelty}, and \emph{discussion depth}. To gain deeper insight into the underlying mechanisms, we further examined the conversation process itself together with user feedback, analyzing the \emph{idea development process} and \emph{interaction dynamics} to understand how the agent’s proactive interventions shaped the collaborative flow.

Our results reveal a complex paradox (\textbf{RQ4}): while the proactive agent successfully mitigated stagnation—generating more novel ideas, maintaining productivity flow, leading to deeper discussion, and encouraging engagement—users reported lower satisfaction compared to the reactive condition. Further analyses attributed this tension primarily to issues of intervention timing and users’ perceived loss of control. Based on these findings, we derive more design insights for aligning proactive interventions with human expectations in collaborative settings.

We hope our work provides actionable design insights and inspires future studies on building socially aware, user-centered AI agents that support more productive and engaging collaborative ideation.

\section{Related Work}
To better understand the idea stagnation problem in group brainstorming and identify research opportunities for conversational proactive AI agents, we review related literature across the following areas:

\subsection{Group Brainstorming and Idea Stagnation}\label{sec:stagnation}

Group brainstorming is a collaborative process where participants generate and develop ideas through open discussion and knowledge sharing \cite{putman2009brainstorming, gerber2009using, paulus1993social, baron2003group}. It plays a critical role in creative problem-solving and innovation by leveraging diverse perspectives to explore a broad solution space \cite{Osborn1953, laughlin1998collective}. However, group brainstorming often faces the challenge of idea stagnation: sessions typically begin with an initial burst of ideas but soon plateau, with a noticeable decline in \textit{\textbf{idea quantity}}, \textit{\textbf{novelty}}, and \textit{\textbf{depth}} as the discussion progresses \cite{kohn_collaborative_2011,baruah2016role}.

One key contributor to this stagnation is \textbf{\textit{knowledge gaps}}\ \cite{paulus2007toward, sutton1996brainstorming}. When participants lack sufficient background knowledge or access to relevant information, they struggle to elaborate on ideas or explore new directions. Without adequate information, discussions often circle around familiar concepts, leading to repetitive and shallow ideas rather than creative breakthroughs \cite{Amabile1988}.

Another important factor is \textbf{\textit{cognitive fixation}}, where exposure to existing ideas narrows participants’ thinking and inhibits the exploration of alternative solutions \cite{kohn_collaborative_2011}. Once a few ideas dominate the discussion, participants may unconsciously limit their search to similar concepts, reducing idea diversity and originality \cite{kohn_collaborative_2011}. This fixation effect prevents groups from expanding into unexplored domains, further reinforcing stagnation \cite{kohn2008examination}.

In addition to cognitive factors, research highlights that poor interaction dynamics, such as \textit{\textbf{social loafing}} and \textit{\textbf{imbalanced participation}}, also contribute significantly to idea stagnation \cite{kohn2008examination, simms2014social,choi2019collectivistic, asmus2005nominal}. When group members fail to actively engage or when participation is uneven, opportunities for collaborative idea building are lost \cite{Latane1979}. In contrast, groups with strong interaction dynamics, characterized by trust, active listening, and balanced participation, are more likely to achieve creative synergy. In such groups, members actively build on and expand each other’s ideas to generate novel solutions \cite{Barczak2010, choi2019collectivistic}. Studies consistently show that maintaining a positive social environment and facilitating balanced participation are critical for sustaining creative momentum in group discussions \cite{paulus2007toward}.

We designed and evaluated our proactive AI conversation agent based on the above aspects to investigate its effectiveness in reducing idea stagnation during group brainstorming sessions. Specifically, we observed and summarized how knowledge gaps, cognitive fixation, and poor interaction dynamics manifest as fine-grained behavioral signals in text-based brainstorming sessions, and used these to guide the design of stagnation-aware proactive agent. We assessed overall idea stagnation by measuring idea generation quantity and how it changed over time, as well as evaluating discussion depth and idea novelty as mentioned above. Further analysis revealed that our proactive AI agent effectively helps bridge knowledge gaps, break cognitive fixations, balance social loafing, and facilitate smoother interaction dynamics.

\subsection{Collaborative AI Tools}
AI technologies have been widely applied to support group discussions by leveraging their fast language processing, information retrieval, and content generation capabilities~\cite{figoli2022ai, kim2021collaborative, wieland2022electronic, memmert2023towards}. Research has shown that these are helpful in improving collaboration quality such as enhance mutual understanding ~\cite{koch2018group, gerardini2024comparing} and manage information flow~\cite{chen2025meetmap}.

For example, using AI systems to provide timely information and visual context can help participants stay aligned and engaged throughout discussions. Jadon et al.~\cite{jadon2024augmented} introduced an AR system for on-the-fly speech-driven referencing, allowing participants to access relevant information without interrupting the flow of conversation. Building on this, MeetMap~\cite{chen2025meetmap} generates real-time dialogue maps to visualize topic progress and maintain focus, while Visual Caption~\cite{liu2023visual} presents visual content based on speech keywords to support conversational grounding. Visual Caption~\cite{anastasiou2025bcause} further enhances shared understanding by restructuring unorganized discussions into logical formats, promoting clearer sense-making and more effective decision-making.

In parallel, AI summarization tools have also been developed to reduce information overload and help participants track key ideas \cite{almazyad2023enhancing, cheng2022mapping}. Wikum~\cite{zhang2017wikum} supports large-scale online conversations through hierarchical summaries, while real-time meeting agents provide live recaps to reduce cognitive load \cite{chen2025meetmap} and help participants stay oriented during fast-paced discussions~\cite{muller_group_nodate}. Similarly, Chen et al.~\cite{chen_are_2025} show that AI-assisted reflection tools can improve focus by helping participants revisit and organize key discussion points.

While this prior work primarily explores AI as a tool for data presentation, visualization, and meeting structuring, our work focuses on investigating how \emph{proactive AI agent} can be designed to mitigate \emph{idea stagnation} by providing timely, context-aware support and fostering smoother human-human interactions without requiring explicit user prompts.  

\subsection{Proactive Conversational AI}
Proactive LLM-based AI offers distinct advantages over reactive systems by \textit{\textbf{anticipating user needs}}, \textit{\textbf{acting without explicit prompts}}, and \textit{\textbf{providing timely, context-aware interventions}} \cite{deng2025proactive}. By continuously monitoring conversational and contextual cues, these systems deliver assistance before users recognize or articulate their own needs. Studies have shown that proactive AI accelerates information exchange~\cite{muller_group_nodate,nomura2024towards}, reduces knowledge gaps~\cite{jadon2024augmented}, and lowers the cognitive burden required to seek assistance~\cite{chen_are_2025,rosenberg2024csi,shaer_ai-augmented_2024}, ultimately fostering smoother collaboration and more productive group discussions \cite{houde_controlling_2025, muller_group_nodate}.

For facilitating group brainstorming, researchers have explored proactive AI to promote more productive collaboration, improve contribution balance \cite{mao2024multi}, and enhance creativity \cite{habib2024does, makhonko2025design}. Proactive AI supports idea development by providing timely information and introducing fresh perspectives when conversations stagnate. For instance, Koala~\cite{muller_group_nodate} proactively suggests relevant facts and new ideas, helping teams overcome creative blocks and maintain idea momentum. Beyond content generation, proactive AI has also been used to subtly cue inactive participants to engage more actively in discussions, helping to balance participation and foster more inclusive collaboration \cite{fujita2020ai}. Houde et al.~\cite{houde_controlling_2025} found that proactive AI interventions significantly boosted idea output, with many AI-generated ideas rated as top-quality. Together, these studies highlight the potential of proactive AI to not only stimulate creative thinking but also sustain collaborative momentum, improve participation dynamics, and reduce the cognitive effort required for knowledge retrieval during brainstorming sessions.

Our work extends prior research by focusing on designing stagnation-aware proactive AI that help with creativity blocks in group brainstorming session. We also contribute detailed analysis on how its influences the \textit{\textbf{idea development process}} and \textit{\textbf{interaction dynamics}} compared to reactive AI, and discussions on design balancing sense of agency and proactivity regarding solving stagnation.

\section{Formative Study for Designing Stagnation-aware Proactive Agent} \label{sec:reactive}
\begin{figure}[H]
    \centering
    \includegraphics[width=0.75\linewidth]{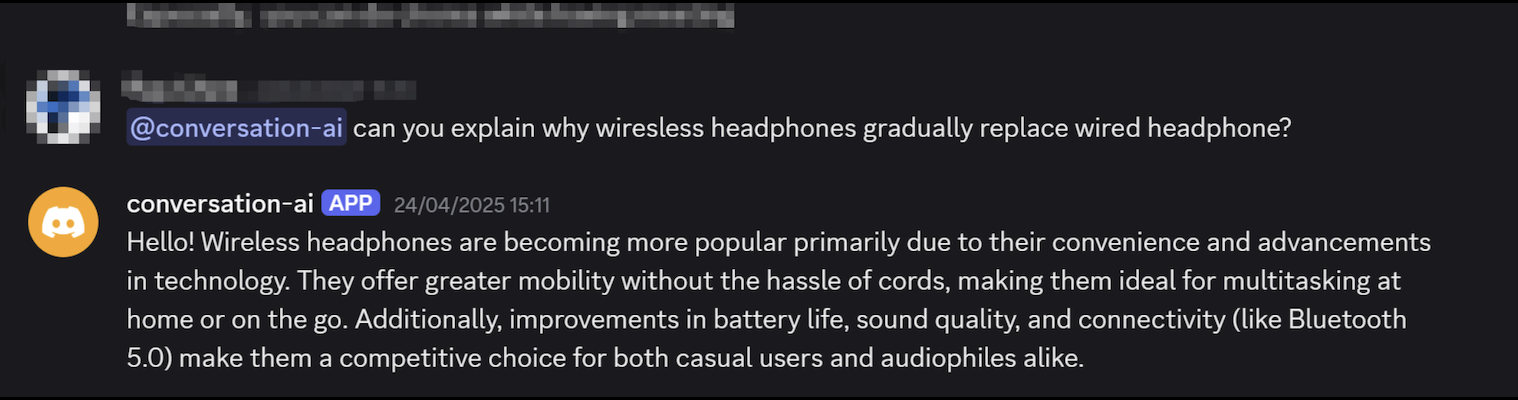}
    \caption{Discord text channel for reactive AI study. Participants must explicitly mention the AI chatbot in order to get a response.}
    \label{fig:discord}
\end{figure}

\subsection{Study Procedure} 
To identify behavioral indicators of idea stagnation and examine the limitations of on-demand support, we conducted a formative study with 18 participants \textit{\sffamily\textcolor{Bittersweet}{(P0--P17)}} (8 female, 10 male; ages 23--37) from diverse academic backgrounds, including computer science, psychology, and finance. To ensure genuine brainstorming, we screened participants to ensure they had \textbf{no expert knowledge} of the assigned topics. Participants are divided into \textbf{9 dyads} and engaged in \textbf{30-minute text-based brainstorming sessions} on Discord, discussing topics that were familiar yet required additional knowledge or deeper insights to sustain meaningful conversation (e.g., ``pros and cons of front-loaded vs. top-loaded washing machines'', ``pros and cons of wireless vs. wired headphones'') to naturally induce creative blocks. Groups were equipped with a reactive AI assistant (powered by OpenAI’s GPT-4o) that responded only when explicitly requested (\bluehighlight{\textit{@conversation-ai}}), as shown in Figure \ref{fig:discord}. To maintain context without API memory, the system prompt injected the full conversation history and current topic into every request; while processing the user's request, the bot displayed a ``typing'' status to provide visual feedback.

Following a system tutorial and a \textbf{3-minute ice-breaking session}, participants were instructed to interact with the AI only if and when they wished, allowing us to capture natural limitations of the reactive agent. During each study session, two researchers actively observed the brainstorming process and jointly marked moments they perceived as significant drops in productivity for subsequent analysis. We also collected timestamped chat logs to support fine-grained post-hoc analysis.

After each session, participants took part in semi-structured interviews focusing on their user experience and completed a \textbf{modified Davison’s Meeting Quality Survey}~\cite{davison_instrument_1997}. We adapted the survey by removing status-related items, which were not applicable to our anonymous text-based setting, and by adding measures to assess the perceived usefulness of the reactive AI. Participants were compensated with a \$15 USD voucher.

Two researchers then did a formative analysis on the resulting dataset, mapping theoretical causes of ideation stagnation in foundational psychology literature, as mentioned in Section~\ref{sec:stagnation}, to concert conversational signals in our text-based brainstorming setting. These insights, together with the identified limitations of the reactive baseline, informed the design guidelines for our proactive agent.

\subsection{Key Observations for Stagnation Signals}\label{sec:guideline}
In this section, we describe how issues such as knowledge gap, cognitive fixation, and poor interaction dynamics manifested as observable behavioral signals in our reactive agent study. By synthesizing conversation log analysis with participant feedback, we derive design guidelines for a stagnation-aware proactive agent to not only capture direct stagnation moment, but also understand how to prevent it.

\paragraph{\textbf{Be aware of expression vagueness and misconceptions, since this knowledge gap may cause shallow discussion and later stagnation.}}
Our results show that participants actively sought assistance to bridge knowledge gaps primarily in two situations: (1) when a participant posed a question to the group and no one knew the answer, prompting them to consult the LLM agent, and (2) when participants attempted to strengthen their arguments with factual support. Indeed, the most frequent type of interaction with the reactive LLM agent involved requests for facts or definitions \textit{\sffamily\textcolor{MidnightBlue}{(52 out of 111)}}. Access to factual information often enabled participants to engage in more focused and in-depth discussions, while also inspiring exploration of new ideas.

Interestingly, some participants also used fact-checking queries as an indirect and socially acceptable way to validate or challenge a collaborator’s ideas without direct confrontation \textit{\sffamily\textcolor{Bittersweet}{(P5, P6, P9, P17)}}. As \textit{\sffamily\textcolor{Bittersweet}{P17}} explained, ``I felt what the other person said wasn’t correct, but I didn’t want to point it out directly because it might sound rude. So, I asked the AI to provide the facts instead.'' When such misconceptions were not addressed—either by participants or via the reactive agent—discussions often became shallow or were abandoned entirely. As \textit{\sffamily\textcolor{Bittersweet}{P1}} noted, ``I don't want to directly say they were wrong, but I also feel it’s meaningless to keep discussing it.''

Despite frequent reliance on the reactive LLM for factual support, knowledge gaps still persisted in situations where participants used \textbf{vague or hedging language} (e.g., ``I think maybe…'', ``I'm not sure if…'') to introduce hypotheses without following up with concrete questions or verification. When neither participant possessed sufficient knowledge and neither consulted the AI, conversations tended to remain superficial and contributed little new information. As \textit{\sffamily\textcolor{Bittersweet}{P11}} reflected, ``There were moments when neither of us really knew about a topic, but we kept discussing it based on assumptions. I didn’t feel confident, so we just briefly touched on it and moved on.''

We observed that such unresolved uncertainty often led to premature topic shifts without meaningful exploration. This, in turn, contributed to later stagnation, as participants felt they had ``already covered'' these topics and did not revisit them when ideas ran out \textit{\sffamily\textcolor{Bittersweet}{(P0, P1, P3, P6, P11)}}. Participants explicitly expressed a desire for proactive AI support that could detect moments of uncertainty and vagueness, and intervene to help validate assumptions and sustain deeper discussion \textit{\sffamily\textcolor{Bittersweet}{(P0, P5, P9, P10, P11, P16)}}.

\paragraph{\textbf{Prolonged silence after brief exchanges is a direct signal of stagnation, and intervene with timely summaries or idea prompts can help.}}
As we observed, idea stagnation frequently manifested as prolonged silence following brief, low-content exchanges. In many cases, participants concluded a topic with short affirmations (e.g., ``yeah,'' ``true'') and then fell silent, signaling that they were ``running out of ideas but didn’t know where to go next'' \textit{\sffamily\textcolor{Bittersweet}{(P12)}}. Such silences often led to later social loafing, as participants reported that they implicitly waited for others to reinitiate the conversation. Although one participant might eventually break the silence (in the worst case, after nearly five minutes in our study), these episodes made the collaboration feel less fluid even when the discussion later resumed \textit{\sffamily\textcolor{Bittersweet}{(P2, P3, P5, P8, P9, P10, P14, P15)}}, and can eventually result in an overall drop in willingness to contribute.

We observed that stagnation was more successfully resolved when participants actively re-established momentum, either by asking the reactive agent to provide a summary \textit{\sffamily\textcolor{MidnightBlue}{(2 out of 111 reactive agent inquiries)}} or by summarizing the discussion themselves \textit{\sffamily\textcolor{MidnightBlue}{(5 out of 9 sessions)}}. These summaries helped break cognitive fixation by allowing participants to regroup, clarify what had already been discussed, and identify new directions for exploration. Participants noted that clear summaries restored focus, clarified the goals of the brainstorming session, and made the process feel more productive and structured \textit{\sffamily\textcolor{Bittersweet}{(P0, P1, P2, P3, P5, P7, P8, P10, P11, P12, P13, P15, P16)}}.

\paragraph{\textbf{Detect off-topic drift while allowing space for topic-related personal experiences sharing.}}
In some cases, idea stagnation occurred despite active back-and-forth communication, when the discussion drifted away from the core brainstorming topic or failed to introduce new information. For example, in one session, after learning that front-loading washing machines typically use less water than top-loaders, a participant expressed surprise and began exploring why this fact was unfamiliar. Although this detour involved active engagement, participants later reported that it caused them to ``forget where we were before'' and required revisiting earlier points to reorient the discussion, leading to repeated or circular exchanges \textit{\sffamily\textcolor{Bittersweet}{(P4, P5, P10, P14, P15)}}.

At the same time, not all apparent topic drift was detrimental. Participants noted that sharing personal stories related to the topic—while not immediately producing concrete ideas or factual contributions, which might look like off-topic drift at first—often felt ``inspiring,'' increased ``group energy,'' and encouraged greater willingness to contribute, ultimately supporting later productivity \textit{\sffamily\textcolor{Bittersweet}{(P0, P2, P3, P5, P7, P14, P17)}}. As a result, when deciding whether to intervene, a proactive agent should distinguish between unproductive off-topic drift and topic-related personal storytelling, and avoid breaking heathy exploration that serve an important motivational or social function.

\paragraph{\textbf{Imbalanced turn-taking behaviors, prolonged message length, and parallel brainstorming break healthy interaction dynamics and can lead to stagnation.}}
In \textit{\sffamily\textcolor{MidnightBlue}{3 out of 9 sessions}}, we observed periods in which one participant temporarily dominated the conversation. This often appeared as a participant repeatedly engaged the reactive agent to elaborate on their own ideas, resulting in multiple long AI responses that primarily supported only that participant's thought. During these periods, the other participant either remained silent or contributed only brief, non-informative responses. Interview data revealed that this imbalance led to disengagement on both sides: the less active participant reported feeling overwhelmed and unsure how to re-enter the discussion (``so many things to process, but I didn’t really care or know what to say''\textit{\sffamily\textcolor{Bittersweet}{(P11, P15)}}), while the dominant participant felt they had ``talked a lot'' and should wait for others to contribute \textit{\sffamily\textcolor{Bittersweet}{(P9, P10, P14)}}. These moments frequently culminated in temporary stagnation.

Beyond participant dominance, the length and structure of AI responses themselves sometimes disrupted natural turn-taking. Participants noted that receiving long lists of ideas at once often fragmented the conversation and reduced shared focus \textit{\sffamily\textcolor{Bittersweet}{(P2, P3, P6, P8, P9, P12)}}. Lengthy AI messages could also lead to prolonged group silence, as participants were unsure whether their collaborators were still reading or processing the response and felt that it was ``more polite to wait for others to speak first'' \textit{\sffamily\textcolor{Bittersweet}{(P16)}}. 

In other cases, long AI outputs encouraged parallel brainstorming, in which participants independently pursued their own ideas without responding to one another. This is an interaction challenge that is specific to text-based collaboration, as participants do not need to follow turn-taking rules so strictly as if in a speech-based brainstorming session. As \textit{\sffamily\textcolor{Bittersweet}{P9}} explained, ``Instead of discussing together, we each picked something and went our own way.'' When such parallel contributions accumulated without explicit integration, participants lost track of each other’s ideas, which further contributed to ideation stagnation. Several participants therefore expressed a desire for a proactive agent that could summarize, align, or explicitly connect parallel ideas to restore shared understanding and conversational flow \textit{\sffamily\textcolor{Bittersweet}{(P0, P4, P11, P12, P14, P15, P16)}}.

\section{System Design} 
\label{system_implementation}
\begin{figure}
    \centering
    \includegraphics[width=0.7\linewidth]{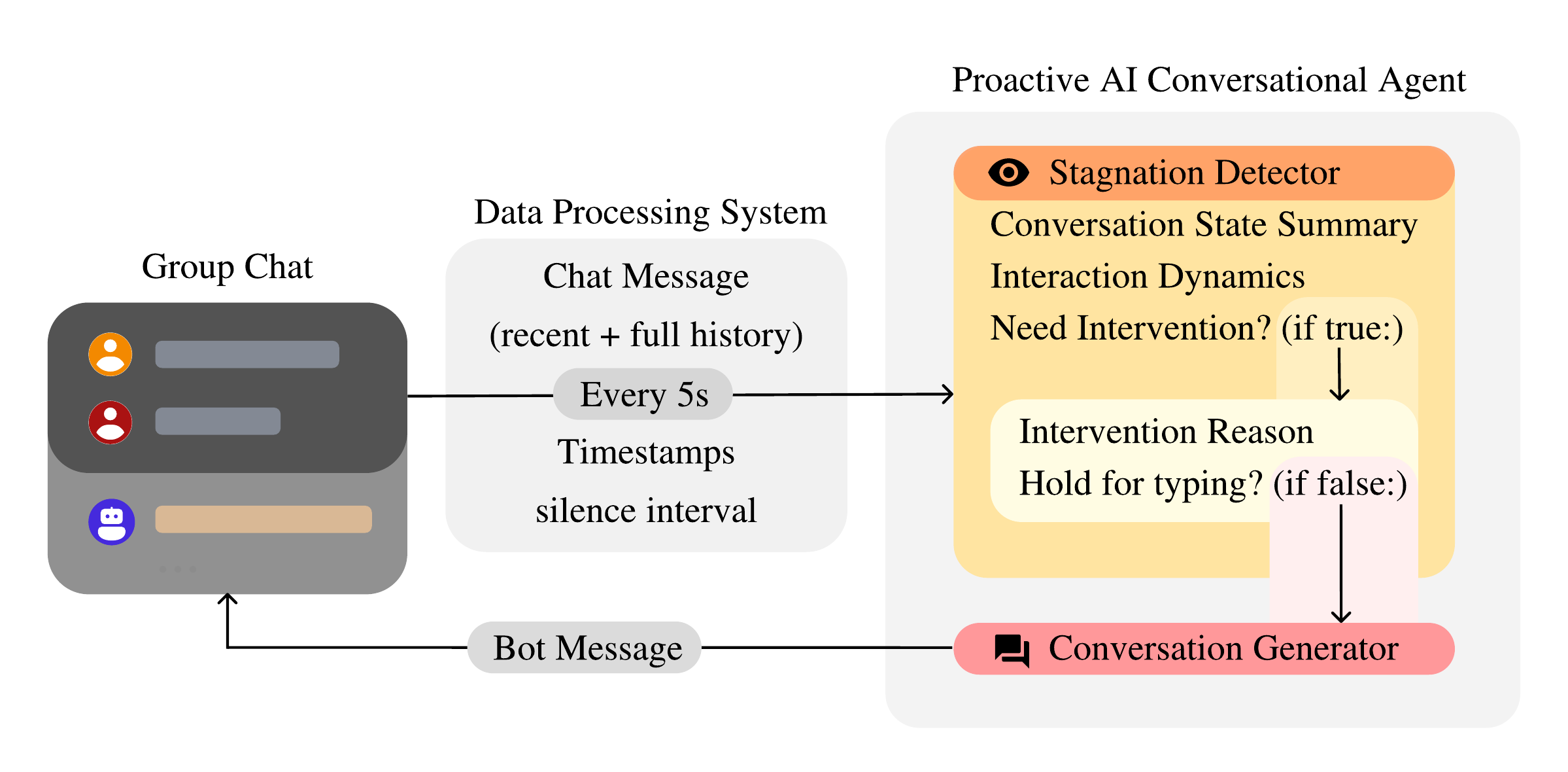}
\caption{System pipeline of the proactive AI conversational agent.}
    \label{fig:system}
\end{figure}

Based on the observation discussed in Section~\ref{sec:guideline}, we defined detailed behavior rules and implemented the proactive AI conversational agent as a Discord chatbot using the OpenAI GPT-4o API. We iterated on the design and divided the proactive agent into a \textbf{\textit{stagnation detector}} and a \textbf{\textit{conversation generator}}. The following are the implementation details:

\subsection{System Pipeline}
As shown in Figure \ref{fig:system}, the proactive AI system integrates both non-AI and AI modules to seamlessly process data, capture potential stagnation signal, and generate proactive intervention. The non-AI data processing system handles data preparation and user activity monitoring, including tracking whether users are actively typing, detecting new messages, and updating the conversation log in real time. It also serves as a communication bridge between the AI modules and the text channel.

A dedicated \textit{\textbf{Stagnation Detector LLM}} continuously analyzes the message content and interaction dynamics to determine if and when the AI should intervene. Based on internal testing, we set the monitoring interval to every 5 seconds to balance LLM processing time, system responsiveness, and conversational fluidity. When an intervention is appropriate, the system triggers the \textit{\textbf{Conversation Generator}} to generate a response. Separating the proactive agent into these two modules can help it following the stagnation detection rules and message generation style in a more focused way, ensuring more stable AI performance.

To increase participant awareness of upcoming AI contributions and help adjust their conversation flow accordingly, we set the proactive AI bot’s status to ``typing'' during response generation as we did for the reactive agent study. Once the message is ready, it is immediately posted to the public text channel as part of the ongoing group conversation.

\subsection{Conversation Data Processing}

To provide meaningful context for the LLM models, we maintain a continuously growing conversation log that records all messages exchanged during the session. Each message entry includes a timestamp and the time interval since the previous message, helping the AI assess conversation pacing and reduce overly frequent interventions.

We also found that separating the conversation history into two segments: \textit{full history} and \textit{recent messages}, helps the AI maintain better attention focus. Based on our testing, setting the recent context to the most recent 10 messages can efficiently ensure that the AI prioritizes the latest discussion points instead of adding out-of-date contributions. Additionally, the interval between the current time and the last message is explicitly provided to help the AI better judge moments of prolonged silence and group pacing.

\subsection{Conversation Monitor Implementation} 

The Stagnation Detector is prompted as a ``judge'' responsible for deciding whether and why a stagnation-aware proactive AI should intervene during group brainstorming. Its behavior is guided by both a general psychological definition of ideation stagnation (characterized by reduced productivity as reflected in declines in idea quantity and quality) to support flexibility and generalization, and by our empirically observed behavioral signals described in Section~\ref{sec:guideline} to enable more effective and precise assistance.

In the prompt, we instruct the Stagnation Detector to explicitly invite the AI to intervene under the following conditions:

\begin{itemize}
    \item \textbf{General Stagnation:} Participants’ productivity slows, indicated by slower exchange of information, repeated discussion that adds little or no new content, or prolonged superficial discussion. The proactive AI can help address potential knowledge gaps, cognitive fixation, or other barriers to idea generation.

    \item \textbf{User Uncertainty and Misconceptions:} Participants express vagueness, confusion, uncertainty, or misconceptions in their statements. Providing factual support may help them clarify ideas and deepen ongoing discussions.

    \item \textbf{Prolonged Silence:} Participants remain silent for an extended period, especially following brief exchanges. Summaries or targeted idea prompts from the AI can help re-engage the group and restore conversational momentum.

    \item \textbf{Off-topic Drift:} The conversation strays from the core brainstorming topic or remains superficial. Gently helping the participation to refocus can help them be productive. But if it is about sharing personal experience related to the topic, be patient and wait for the participant to finish.

    \item \textbf{Imbalanced Participation:} One participant dominates the conversation, limiting input from others. Encouraging less active participants to contribute can introduce new perspectives and balance the interaction.

    \item \textbf{Parallel Brainstorming:} Participants pursue ideas independently in parallel threads, risking misalignment and reduced shared understanding. Connecting and integrating these parallel contributions can support healthier interaction dynamics and collaborative ideation.
\end{itemize}

The stagnation detector reviews the conversation log at a fixed 5-second interval and produces structured outputs, using the following fields:

\begin{itemize}
    \item \textbf{Conversation State Summary:} A brief description of the current conversational state and a diagnose of whether stagnation signals are in sight.
    
    \item \textbf{Interaction Dynamics:} An overview of who is interacting with whom, who remains silent, whether ideas are connected or fragmented, and the pace of the conversation. If AI inserts a message, whether it is going to break the natural user interaction flow or normal conversation pace.

    \item \textbf{Intervention:} A binary decision (\textit{yes} / \textit{no}) indicating whether the AI should step in, based on the previous behavior rules and weighing the cost and benefit.

    \item \textbf{Reason:} A concise explanation justifying the intervention decision for why and how proactive intervention can/cannot help with idea stagnation.

    \item \textbf{HoldForTyping:} A control signal determining whether the AI should immediately generate a response or wait to avoid interrupting ongoing user typing activity. Only interrupt typing if potential user contribution may even make the stagnation worse.
\end{itemize}

\subsection{Conversation Generator} 

The Conversation Generator is responsible for producing timely and contextually appropriate interventions. It takes as input the structured judgment produced by the Stagnation Detector, together with the full conversation log (also segmented into historical and recent messages as processed for the Stagnation Detector), to ensure that its responses are well aligned with the current stagnation context.

The Conversation Generator is implemented as an LLM-based role-playing assistant designed specifically for group brainstorming. Its prompt positions it as an \textit{``expert assistant who helps resolve idea stagnation in group brainstorming and speaks only when necessary.''} Rather than acting as a full conversational participant, the agent adopts a supportive role aimed at alleviating stagnation while preserving participants’ control over the direction and content of the discussion, consistent with prior findings that users prefer to retain primary agency in collaborative interactions with proactive AI systems~\cite{mixed-init}.

To guide intervention behavior without overly constraining generation, we provided the model with a set of representative intervention strategies for bridging knowledge gaps, breaking cognitive fixations, and maintaining healthy interaction dynamics as reference examples. At the same time, the prompt explicitly allows the model to generate interventions beyond these examples, supporting flexibility and contextual adaptation. Finally, we specify detailed message presentation constraints grounded in principles of mixed-initiative user interface design~\cite{mixed-init}, ensuring that interventions remain concise, timely, and minimally disruptive.

\begin{itemize}
    \item \textbf{Factual Support:} The agent provides concise facts, definitions, or statistics to bridge knowledge gaps and correct misconceptions. When appropriate, it includes brief explanations to clarify underlying mechanisms, support shared understanding, and stimulate creative thinking.
    
    \item \textbf{Idea Generation:} To help overcome cognitive fixation, the agent selectively proposes new ideas while limiting the number of suggestions per intervention, avoiding cognitive overload and maintaining a focused discussion.

    \item \textbf{Summarization and Direction:} When the conversation becomes lengthy, divergent, or stagnant, the agent offers concise summaries and suggests clear next steps to help participants reorient, breaking fixation and sustain conversation momentum.

    \item \textbf{Inviting Participation:} When participation becomes imbalanced, the agent gently invites quieter participants to contribute by connecting their previous ideas to the current discussion, prompting reflection or asking open-ended questions.

    \item \textbf{Message Style:} The agent keeps responses short and focused—typically under 30 words unless a brief explanation is necessary—to preserve conversational flow and minimize cognitive load. It adopts a friendly yet neutral tone, avoiding excessive formality or strong personality cues that could introduce social pressure or disrupt the group’s interaction dynamics.
\end{itemize}

We also handle the special case where the conversation generator replies directly to its own message when participants do not respond for an extended period. In such cases, the generator attempts to further elaborate on or clarify its previous message, providing additional explanations or examples to re-engage participants and prompt further discussion.

\subsection{Pre-study Feasibility Checks}
Before the formal user study, we ran preliminary feasibility checks to verify end-to-end functionality and to tune prompt/rule parameters. Two researchers conducted several mock brainstorming sessions, adjusting prompts and system parameters until the proactive agent’s behavior was satisfactory. In each run, researchers spot-checked the Conversation Monitor’s outputs against the unfolding dialogue and reviewed the Conversation Generator for alignment with the design guidelines. We also stress-tested edge cases, such as prolonged silences, off-topic drift, and plausible claims. We did not formally pre-validate that the proactive agent ``worked as expected'', because there is no universal ground truth for ``correct'' intervention and many conversational cues are implicit and subjective; additionally, LLM behavior is non-deterministic. Instead, we examined timing appropriateness through participant feedback and post hoc analysis to see how differently the LLM follows the behavior rules from real human; see discussion in Section~\ref{subsec:intervention-timing} for details.
\section{Comparative Study: Brainstorming with Stagnation-aware Proactive AI Agent}  \label{system-design}
We conducted a second user study to evaluate the effectiveness of our stagnation-aware proactive AI agent in addressing idea stagnation, especially compared to the previous reactive AI agent. We further analyze the study data to gain insights into how exactly the proactive approach influence idea development and interaction dynamics, as well as user experience.  

\subsection{Study Procedure}  
We conducted an additional set of 9 brainstorming sessions with the same 18 participants from the formative study with the stagnation-aware proactive AI agent. The study setup mirrored the earlier sessions: participants brainstormed in pairs via Discord, with each session lasting 30 minutes. We used the same set of discussion topics as in the reactive condition, counterbalanced across conditions, and ensured that no participant discussed the same topic in both sessions to minimize learning effects. As before, we verified that none of the participants were experts in the assigned topics.

Following each session, participants completed the \textbf{\textit{modified Davison’s Meeting Quality Survey}} described in Section~\ref{fig:reactive}, along with additional 5-point Likert-scale items designed to gather feedback on the timing and style of the proactive interventions.

\subsection{Study Analysis Methods}  
To evaluate how the stagnation-aware proactive agent influenced brainstorming compared to the reactive agent, two researchers with expertise in conversational analysis manually reviewed the timestamped conversation histories from both studies. Given our focus on the system’s impact on mitigating idea stagnation, the analysis centered on metrics shown to reflect stagnation-related patterns in prior work \cite{kohn_collaborative_2011, baruah2016role}. Specifically, we examined: (1) \textit{idea quantity} as a measure of overall productivity; (2) \textit{discussion depth} to assess how thoroughly ideas were explored before being abandoned; (3) the temporal \textit{distribution of idea generation} as an indicator of sustained productivity momentum; and (4) average \textit{idea novelty} within each group discussion.
In addition, we analyzed \textit{idea ownership} to determine whether ideas originated from participants, the proactive agent, or co-construction for collaborative insights. To better understand the mechanisms underlying these effects, we further examined changes in \textit{idea development patterns} and \textit{interaction dynamics}, focusing on how the proactive agent’s interventions shaped idea evolution and collaborative engagement in ways that reduced stagnation.

More specifically, \textit{idea ownership} refers to who initiated discussion around a concrete idea. Ownership was coded as \textit{``user''}, \textit{``AI''}, or \textit{``hybrid''}. This labeling was determined by identifying who first introduced the key concept associated with an idea, or whether those keywords were directly derived from a preceding message by another speaker. For example, if a human participant introduces a new idea: ``I think one of the pros of front-loaded machines is that they can stack with a dryer to save space'', and this is the first occurrence of the concept ``save space'', ``user'' is assigned ownership of the idea, even if later the proactive AI provides related factual information or comments. In contrast, for instance, following the AI’s statement ``Front-loading washing machines save energy since they use less water…,'' a participant responds, ``So maybe front-loaders also save money by having a less expensive utility bill? Are they also cheaper to buy?'', the resulting idea discussion (compare price or cost) is labeled as \textit{``hybrid''}.

\textit{Discussion depth} was coded into three levels: \textit{``no follow-up''}, \textit{``lightly discussed''}, and \textit{``heavily discussed''}. An idea was labeled as \textit{``no follow-up''} if it was mentioned but not taken up by other participants, indicated by an immediate topic shift or lack of response. An idea was labeled as \textit{``lightly discussed''} if it received brief acknowledgment or limited commentary from others without substantial elaboration, typically consisting of one or two short responses. An idea was labeled as \textit{``heavily discussed''} if it became a central focus of the conversation, with participants actively building on it through extended back-and-forth discussion, such as elaborating the idea, offering supporting facts, opinions, or examples, examining it from multiple perspectives, or exploring its broader implications.

To evaluate the distribution of idea generation, we analyzed the timestamps of messages that introduced new ideas and calculated the number of ideas generated in 5-minute intervals over each 30-minute session for both reactive and proactive conditions. This analysis helps reveal how conversational flow changes over time and whether productivity decreases, which is an important indicator of idea stagnation \cite{kohn_collaborative_2011}.

We assessed the novelty of each idea using BERT-based semantic similarity measures \cite{lagzian_multi-novelty_2025}. Intuitively, BERT maps each idea into a vector in a \emph{semantic space}, where ideas with similar meaning (even if phrased differently) lie close together. We treat novelty as \emph{semantic distance} from earlier ideas in the session: we compute the cosine similarity between each new idea and previously discussed ideas; lower similarity means the idea is semantically more distinct (i.e., more novel). The average novelty was calculated as:
\[
\text{Average Novelty} = 1 - \frac{1}{n(n-1)} \sum_{i=1}^{n} \sum_{\substack{j=1 \\ j \ne i}}^{n} \cos\left(\vec{x}_i, \vec{x}_j\right)
\]
where \( n \) is the total number of ideas and \( \cos(\vec{x}_i, \vec{x}_j) \) is the cosine similarity between ideas \( i \) and \( j \). This embedding-based approach captures meaning beyond keywords, so paraphrases are not mistaken for novelty. (Limitation: it reflects semantic distinctness, not value or feasibility.) We then compared average novelty scores across conditions.

We further analyzed the post-study interview data to gain deeper insights into participants’ experiences, their perceptions of the AI’s role and behavior, and the challenges involved in designing an effective proactive AI for group brainstorming.
\section{How Proactive Agent Influences Idea Stagnation Compared to Reactive Agent}

In this section, we present key findings examining how the stagnation-aware proactive agent influences group brainstorming and helps alleviate idea stagnation compared with the previous reactive approach. We analyze how proactive interventions promote idea generation and development, maintain production flow, and improve participant interactions. These insights inform the design of future systems for effectively mitigating idea stagnation in collaborative discussions.
\begin{figure}
    \centering
    \includegraphics[width=0.5\linewidth]{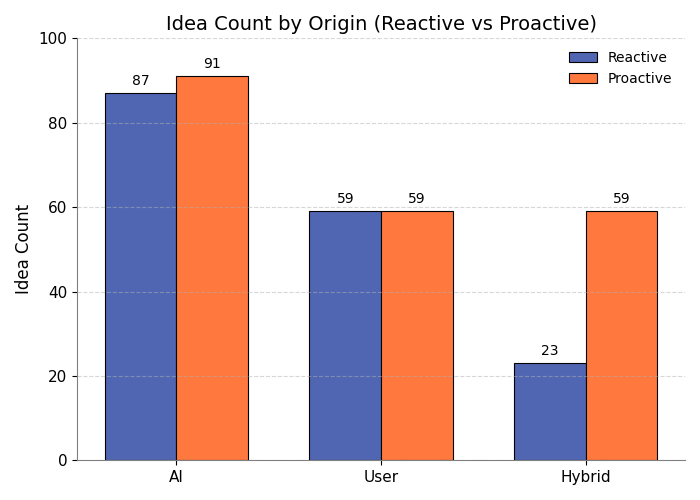}
\caption{Total number of ideas generated in each condition by origin: AI-generated, user-generated, and hybrid (AI–user collaborative).}

    \label{fig:idea-count}
\end{figure}

\begin{figure}[ht]
    \centering
    \begin{subfigure}[b]{0.48\linewidth}
        \centering
        \includegraphics[width=\linewidth]{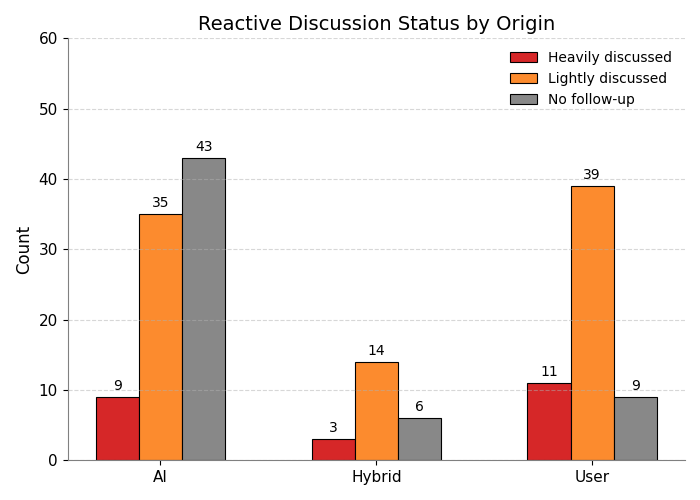}
        \caption{Reactive AI Idea Discussion}
        \label{fig:reactive}
    \end{subfigure}
    \hfill
    \begin{subfigure}[b]{0.48\linewidth}
        \centering
        \includegraphics[width=\linewidth]{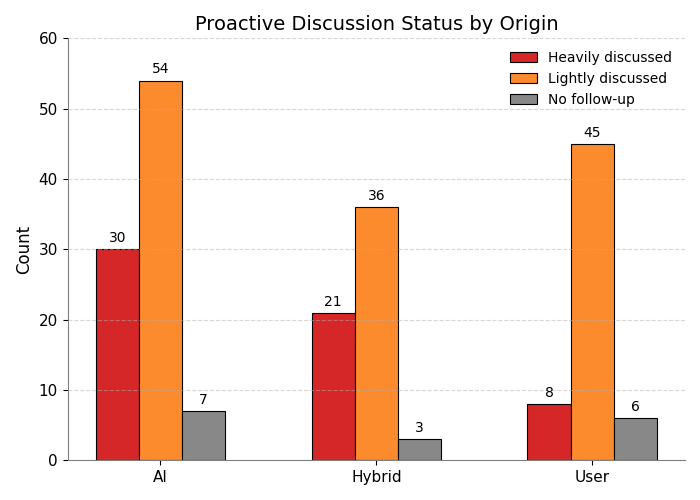}
        \caption{Proactive AI Idea Discussion}
        \label{fig:proactive}
    \end{subfigure}
    \caption{Comparison between idea discussion depth with reactive and proactive AI.}
    \label{fig:discussion_comparison}
\end{figure}

\begin{figure}
    \centering
    \includegraphics[width=1.0\linewidth]{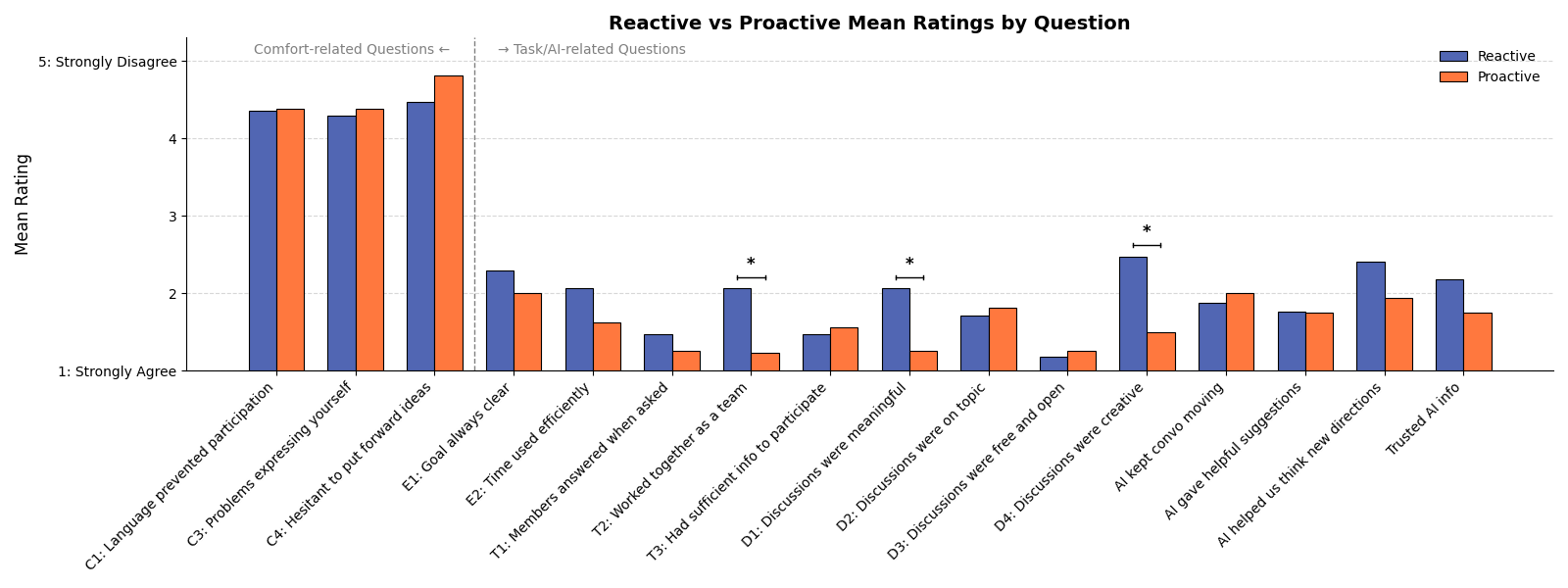}
\caption{Mean participant ratings for each survey item comparing the reactive and proactive AI conditions. Lower scores indicate stronger agreement (1 = Strongly Agree, 5 = Strongly Disagree). Note that for C1–C4 (comfort-related items), lower scores reflect more negative experiences (e.g., stronger agreement with barriers to participation). Asterisks (*) denote statistically significant differences ($p < .05$) between conditions.}

    \label{fig:survey}
\end{figure}

\begin{figure}
    \centering
    \includegraphics[width=0.75\linewidth]{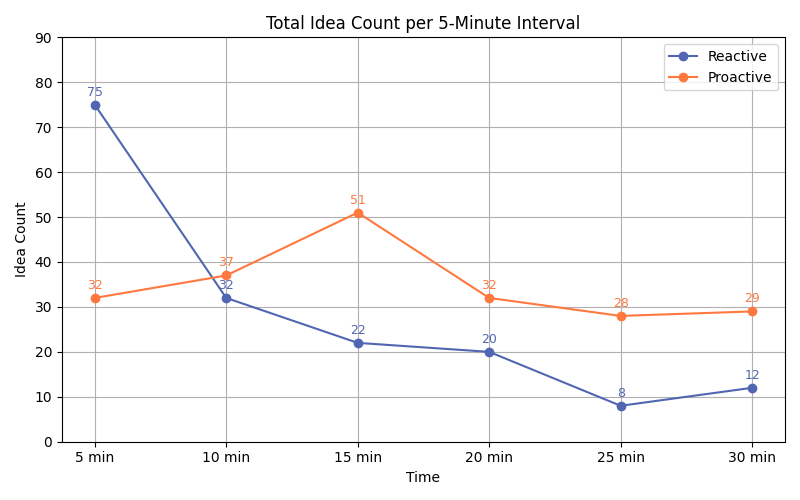}
\caption{Total idea count per 5-minute interval across reactive and proactive AI conditions. The reactive condition showed a sharp initial peak followed by a decline, while the proactive condition maintained more consistent idea generation over time.}

    \label{fig:idea-trend}
\end{figure}

\subsection{Brainstorming Results}

We evaluate and compare the brainstorming results regarding the key idea stagnation factors between sessions using reactive and proactive AI. The analysis shows that proactive AI positively impacts idea quantity, consistent productivity, idea development, and creativity. Detailed results are presented below.

\paragraph{\textbf{Proactive AI encourages the generation of more and better-developed ideas.}}  
As shown in Figure~\ref{fig:discussion_comparison}, sessions with proactive AI generated a total of 209 ideas, with 54 lightly discussed and 30 developed in depth. In contrast, reactive AI sessions produced 169 ideas, with 35 lightly discussed and only 9 thoroughly explored. These results indicate that proactive AI not only stimulates greater idea generation but also supports participants in elaborating and extending ideas more fully. By encouraging deeper exploration and reducing the number of ideas left underdeveloped, proactive AI helps mitigate idea stagnation. This outcome is further supported by survey responses, where participants rated meetings with proactive AI as significantly more meaningful than those with reactive AI (\textit{paired t-test}, \textit{p}~<~0.05).

\paragraph{\textbf{Proactive AI helps maintain productivity over time.}}
The major indicator of idea stagnation is a decline in idea generation as a session progresses. As shown in Figure~\ref{fig:idea-trend}, idea generation in the reactive AI condition drops sharply over time, showing a clear ``creativity plateau'' as a typical indicator for stagnation~\cite{kohn_collaborative_2011,baruah2016role}, whereas the proactive AI condition maintains a steadier flow of ideas throughout the session. Further analysis of the conversation logs reveals that the early peak in the reactive condition often resulted from surface-level idea generation without deeper exploration. In contrast, the stagnation-aware proactive AI not only sustained idea generation but also encouraged more thorough development of valuable ideas. These findings suggest that proactive AI helps maintain creative momentum and mitigates idea stagnation by supporting both continuous idea flow and deeper engagement.

\begin{figure}[t]
  \centering
    \begin{subfigure}[t]{0.48\linewidth}
    \includegraphics[width=\linewidth]{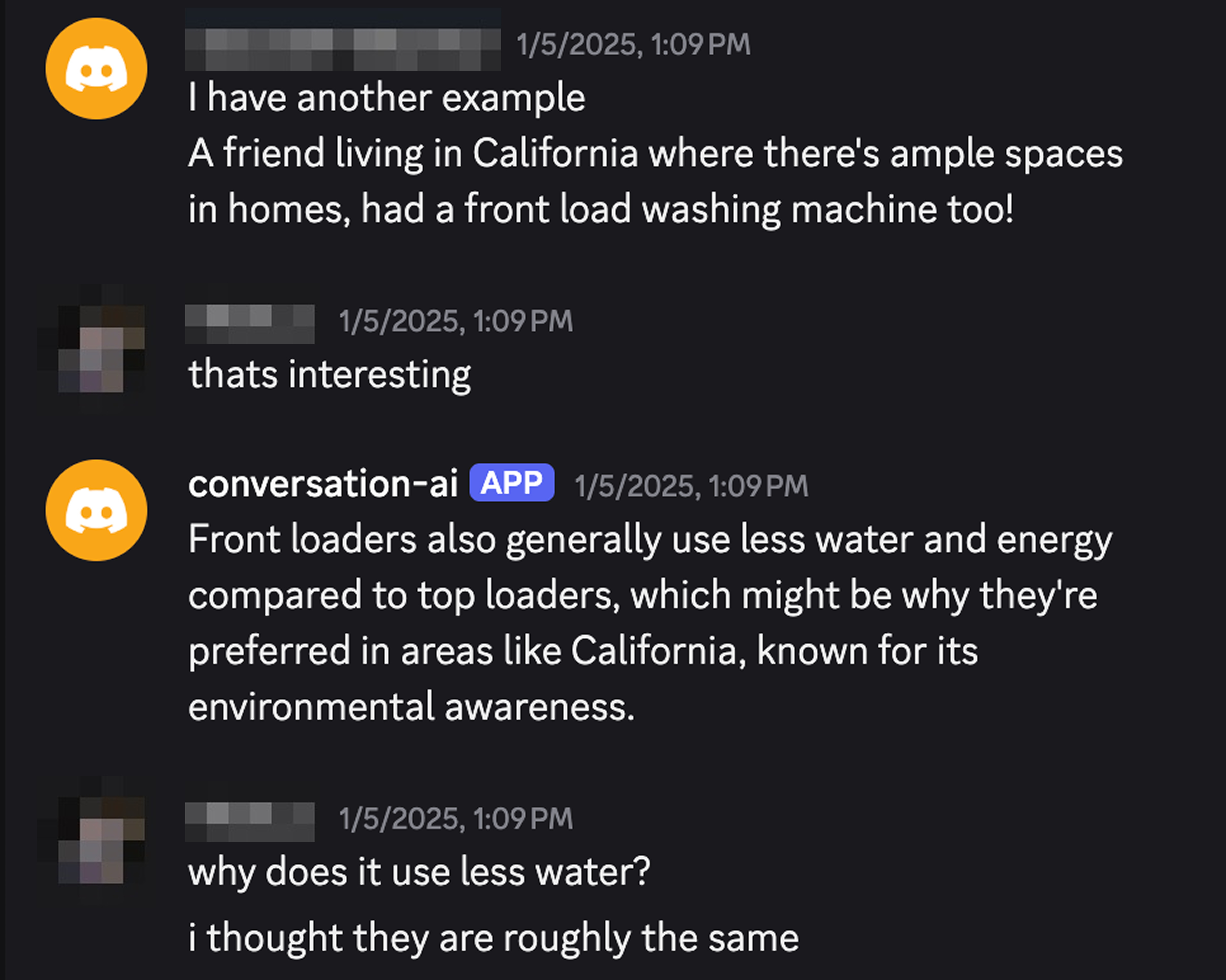}
    \caption{}
  \end{subfigure}
  \begin{subfigure}[t]{0.48\linewidth}
    \includegraphics[width=\linewidth]{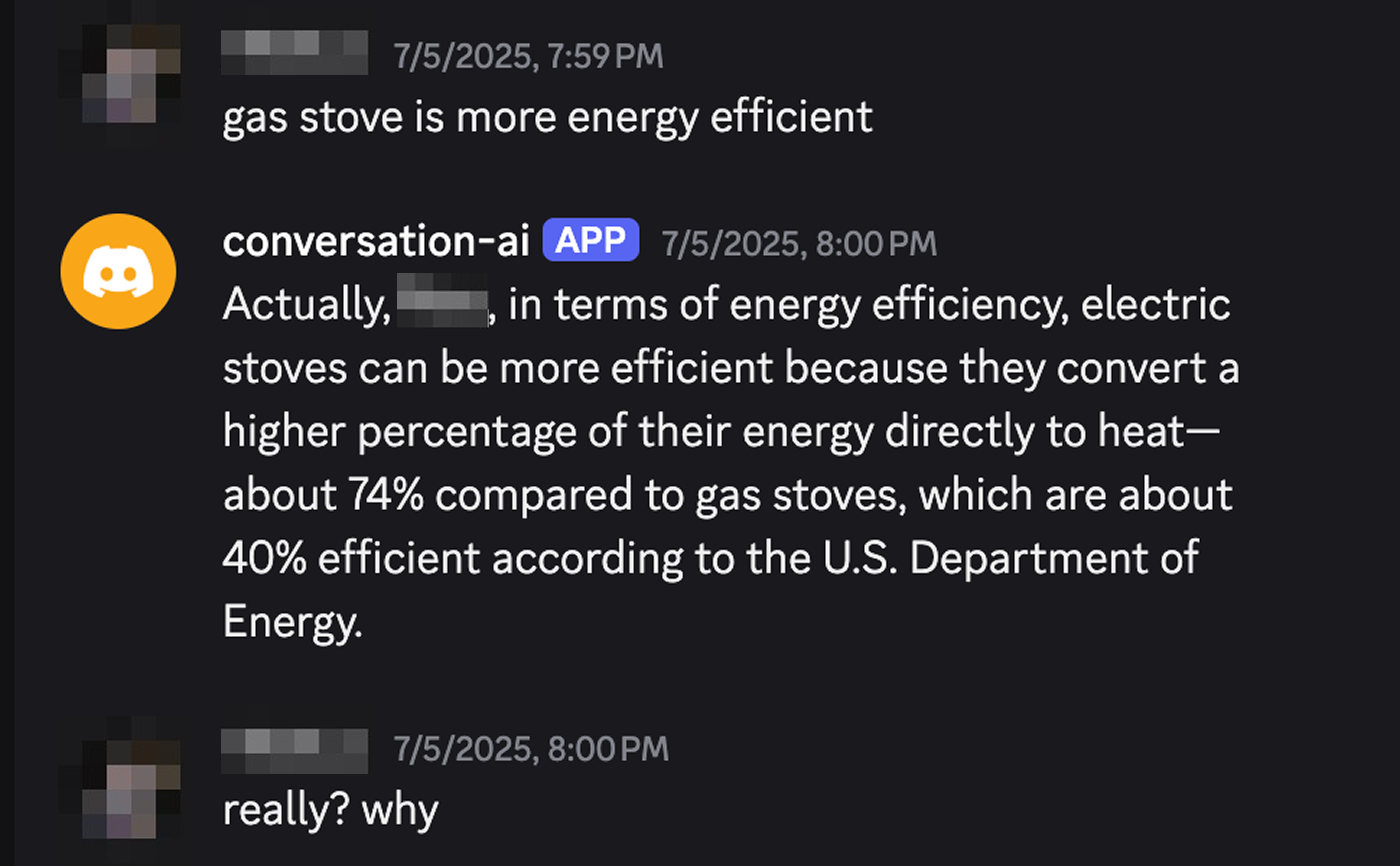}
    \caption{}
  \end{subfigure}\hfill
  \caption{Proactive AI can deepen discussion by (a) making vague ideas concrete with concise factual cues and (b) correcting misconceptions.}
  \label{fig:convo-pair}
\end{figure}

\begin{figure}
    \centering
    \includegraphics[width=0.5\linewidth]{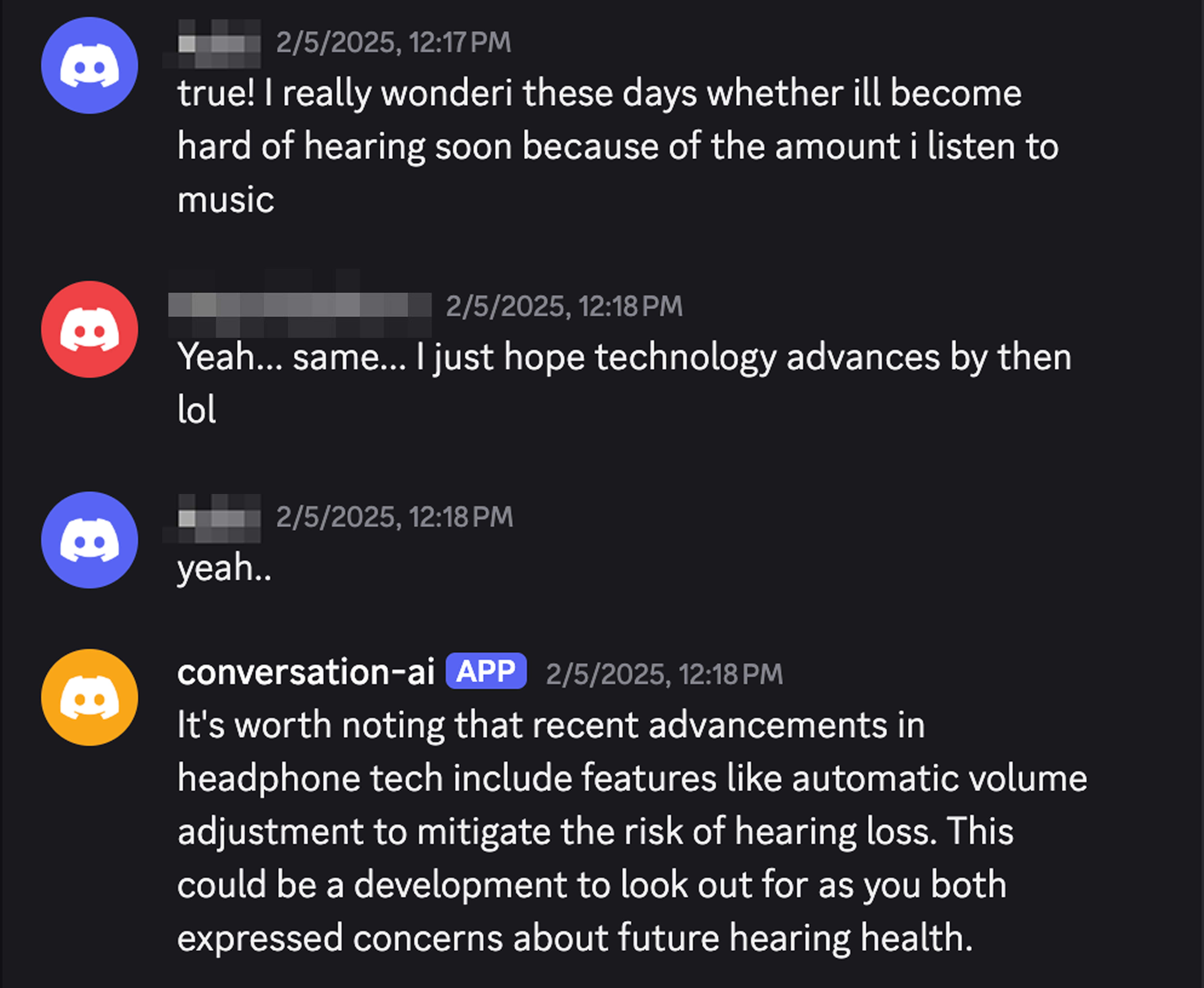}
    \caption{Proactive AI deepens the discussion with timely, concise facts.}
    \label{fig:convo-1}
\end{figure}

\paragraph{\textbf{Proactive AI promotes novel and creative thinking.}}  

Participants generated significantly more novel and diverse ideas with proactive AI support. Using a BERT-based semantic similarity measure \cite{lagzian_multi-novelty_2025}, we calculated an average novelty score of 0.59 for proactive AI sessions, compared to 0.48 for reactive AI sessions—a statistically significant difference (\textit{paired t-test}, \textit{p}~<~0.05). 

Survey responses shown in Figure~\ref{fig:survey} further support this finding, with participants reporting that brainstorming with proactive AI felt significantly more creative and exploratory (\textit{paired t-test}, \textit{p}~<~0.05). Higher creativity and novelty in idea generation are known to counteract idea stagnation by opening up new directions for discussion and re-energizing group engagement \cite{coursey2020divergent, bjorkman2004design}. These results suggest that proactive AI helps sustain creative momentum, making it easier for participants to recover from or avoid moments of stagnation. Qualitatively, as an illustrative example, when brainstorming on \emph{wired vs.\ wireless headphones}, reactive discussions centered on convenience and headline specs—wire-related constraints, such as restricted movement, tangling), battery life, audio quality, and latency; whereas with proactive support, the topics broadened to adaptability across devices, ecosystem fit, and industry trends, yielding more novel directions. Participants noted that ``it felt more creative as the AI slipped in like a teammate and kept a good brainstorming vibe'' \textit{\sffamily\textcolor{Bittersweet}{(P7)}}, and that it ``added things I wouldn’t even think to ask, which sparked new angles'' \textit{\sffamily\textcolor{Bittersweet}{(P1, P2, P7, P11)}}.

\subsection{Stagnation-aware Proactive AI's Influence on Idea Development Process}
To better understand how proactive AI achieved these positive effects in mitigating idea stagnation, we conducted a detailed analysis of its impact on the idea development process compared to reactive AI. This analysis focuses on three key aspects: \textit{idea initiation}, \textit{idea follow-up}, and \textit{idea shifting}. The key findings are summarized as follows:

\paragraph{\textbf{For idea initiation: stagnation-aware proactive AI encourages participants to raise vague ideas and helps make them concrete through timely support.}}   

As shown in Figure~\ref{fig:idea-count}, the AI initiated a larger proportion of new ideas in both the reactive and proactive AI agent conditions, with the proactive AI contributing slightly more original ideas. The number of user-initiated original ideas remained similar across both conditions. However, the proactive AI condition resulted in significantly more hybrid ideas that are collaboratively developed through human-AI interaction, suggesting a more successful human-AI collaboration. For instance, in Figure~\ref{fig:convo-pair} (a), the agent transformed a casual anecdote about a friend’s experience into a concrete brainstorming direction by providing a concise rationale for the observation. Proactive agent can also correct early misconceptions or vague framing so that subsequent discussion proceeds on a sound premise. Participants noted that these timely explanations made them more confident in suggesting uncertain ideas, knowing the AI would supply missing pieces or sanity-check claims \textit{\sffamily\textcolor{Bittersweet}{(P3, P5, P6, P11, P12, P14)}}. For example, in Figure~\ref{fig:convo-pair} (b), a participant opened with a plausible claim about gas-stove efficiency; the proactive agent offered a concise, evidence-based comparison that corrected the misconception and prompted deeper follow-up.

In contrast, with reactive AI, participants were more hesitant to suggest uncertain ideas, as triggering the AI interrupted their direct interaction with the other participant. As \textit{\sffamily\textcolor{Bittersweet}{P8}} explained, ``I hesitated to trigger the reactive AI too often because I wanted to stay focused on the conversation with the other person. I only used it when the question felt really necessary or when we were clearly stuck.'' As a result, discussions in the reactive condition often remained superficial, with fewer opportunities to develop and branch out new ideas.

\paragraph{\textbf{For idea development: stagnation-aware proactive AI facilitates more successful idea follow-up and branching by breaking cognitive fixation and filling knowledge gaps.}}  

Figure~\ref{fig:discussion_comparison} presents the distribution of idea follow-up outcomes by idea origin (``AI-initiated'', ``hybrid'', and ``user-initiated'') under reactive and proactive AI conditions. Proactive AI significantly increased idea follow-up rates, particularly for AI-initiated and hybrid ideas. In contrast, under the reactive AI condition, many AI-initiated ideas remained unexplored, and hybrid ideas rarely progressed beyond light discussion. User-initiated ideas showed minimal differences between the two conditions, suggesting that proactive AI primarily facilitates collaborative human-AI idea building.

The analysis of the conversation logs revealed that in the reactive AI condition, participants often missed opportunities to develop or deepen ideas due to cognitive fixation. As participants noted, they did not always recognize that ideas had the potential to be further developed and thus did not ask the AI for support \textit{\sffamily\textcolor{Bittersweet}{(P4, P12)}}. In contrast, proactive AI helped break this fixation by providing timely facts and explanations that acted as cognitive prompts, encouraging participants to explore related directions before prematurely shifting to new topics. For example, in Figure~\ref{fig:convo-1}, after participants voiced general worries about hearing damages in a headphones brainstorming session, the thread slowed to brief acknowledgments (e.g., ``yeah..''), signaling exhaustion; the proactive agent then added a concise, concrete cue to re-energize the discussion and kept it moving. As \textit{\sffamily\textcolor{Bittersweet}{P2}} observed, ``The AI would throw in a fact just when we were running out of things to say, and it helped us dig deeper instead of jumping to something new.'' Similarly, \textit{\sffamily\textcolor{Bittersweet}{P11}} reflected, ``Sometimes the AI’s explanation made me realize we hadn’t really thought through an idea fully, so we kept going rather than dropping it.''

\paragraph{\textbf{For idea shifting: stagnation-aware proactive AI eases topic transitions during stagnation by counterbalancing social loafing to summarize progress and suggest new directions.}}  

Detailed analysis of the conversation content revealed key differences in how topics evolved under the two conditions. In reactive AI sessions, conversations were often marked by stagnation and abrupt topic shifts, usually following prolonged silence—14.56 minutes (48.53\%) of the 30-minute session were silent, compared to 6.95 minutes (23.2\%) in the proactive condition. These silences often led to hesitation before participants either turned to the AI for general direction suggestions or eventually introduced new ideas themselves. In contrast, proactive AI sessions exhibited more natural and continuous idea branching. Participants also reported that it felt easier to keep the conversation flowing with proactive AI, whereas in reactive AI sessions, they had to consciously think about how to move the discussion forward \textit{\sffamily\textcolor{Bittersweet}{(P1, P2, P7, P14, P16)}}.

In addition to directly providing facts and explanations to sustain momentum and foster idea exploration, participants also highlighted the value of the proactive AI’s summarization and direction-suggesting intervention \textit{\sffamily\textcolor{Bittersweet}{(P0, P3, P7, P8, P10, P12, P14, P17)}}. This may be because, during moments of stagnation, people often fall into \textit{social loafing} 
 \cite{kohn2008examination, simms2014social,choi2019collectivistic, asmus2005nominal}, passively waiting for others to make the next move. As \textit{\sffamily\textcolor{Bittersweet}{P7}} noted, ``When we run out of ideas and get stuck, I tend to wait for others to say something, but sometimes we just both wait''. With stagnation-aware proactive AI, however, participants felt that the AI actively took responsibility for moving the conversation forward. ``When we’re slowing down, the AI makes an effort to propose new ideas, so it’s easier for us to re-engage'' (\textit{\sffamily\textcolor{Bittersweet}{(P4)}}). As \textit{\sffamily\textcolor{Bittersweet}{P17}} noted, ``The timely summary let us naturally start to discuss we’ve already covered. Instead of silently thinking individually, we can better work out what to do next together.''

\subsection{Proactive AI's Influence on Interaction Dynamics}
We also provide insights into how stagnation-aware proactive AI influences interaction dynamics, including overall conversation pace and human-human interaction. Understanding these dynamics is essential for designing proactive AI systems that effectively address idea stagnation by ensuring interventions are supportive of both individual reflection and collaborative idea development.

\paragraph{\textbf{Proactive AI accelerates conversation flow, but may pressure participants to respond quickly with less reflection.}}
Conversations in the proactive AI sessions were generally faster-paced, with shorter pauses and less waiting between turns. On average, proactive sessions had a message interval of 17.74 seconds, compared to 32.89 seconds in reactive sessions. Additionally, users sent more messages overall in proactive sessions—106.25 messages on average, versus 62.22 in reactive ones. This increased pace contributed to a more engaging and productive meeting experience, as participants felt the discussion maintained momentum and avoided stagnation \textit{\sffamily\textcolor{Bittersweet}{(P0, P3, P4, P7, P9, P12, P15, P16, P17)}}.

However, several participants also noted that the faster pace sometimes created a sense of urgency, making them feel like they needed to ``race to respond before the AI interjected'' \textit{\sffamily\textcolor{Bittersweet}{(P2, P11, P16)}}. This suggests that while a faster pace can enhance engagement, overly frequent AI interventions may inadvertently pressure participants, disrupt natural turn-taking, and discourage them from taking time to reflect. This can lead participants to lose their sense of leadership in the discussion, become more reactive, and increasingly rely on the AI’s input instead of engaging in deeper, independent thinking.

\paragraph{\textbf{The proactive natural of message insertion preserves natural human-to-human interaction by integrating seamlessly into the user's conversation and reducing conversational effort.}}  
 
The majority of participants reported that the stagnation-aware proactive AI helped them stay more focused on interacting with their human partner \textit{\sffamily\textcolor{Bittersweet}{(P0, P2, P3, P6, P7, P8, P9, P12, P13, P17)}}. This perception is further supported by the survey results, where participants rated teamwork significantly higher in the proactive AI condition compared to the reactive condition (see Figure~\ref{fig:survey}). In the reactive AI condition, participants often felt they had to mentally switch from group conversation to directly interacting with the AI, disrupting the natural flow of human–human dialogue \textit{\sffamily\textcolor{Bittersweet}{(P1, P5, P14)}}. As \textit{\sffamily\textcolor{Bittersweet}{P14}} noted, ``With reactive AI, it felt like pausing the conversation to look something up, and I didn’t want to interrupt if the other participant started using it''. These frequent cognitive shifts and conversational breaks might interrupt the sustained focus and collaborative momentum needed for idea development \cite{paulus2018enhancing}.

In contrast, during proactive AI sessions, participants experienced the AI as a seamless, attentive part of the conversation. They described the proactive AI as ``passively present but always aware of the discussion and ready to contribute at the right moment'' \textit{\sffamily\textcolor{Bittersweet}{(P1)}}. This created a shared conversational space where every message felt naturally visible to both their partner and the AI, reducing the need for mental context switching. As \textit{\sffamily\textcolor{Bittersweet}{P15}} described, it felt like the AI was ``always there''. making communication more relaxed and effortless.

Participants noted that even when they expected specifically the proactive AI to answer a question, they can express it naturally as if talking to the whole group \textit{\sffamily\textcolor{Bittersweet}{(P6, P7, P16)}}. As one participant described, ``I don't need to stop my interaction with others, as the AI will drop helpful information while we are naturally discussing.'' The proactive AI’s message style also contributed to this smooth integration; participants found its responses ``shorter and more human-like, making them easier to process'' \textit{\sffamily\textcolor{Bittersweet}{(P7)}}. This made interactions feel like a continuous dialogue rather than task-oriented exchanges. Additionally, participants felt comfortable using pronouns and conversational shortcuts to refer to earlier topics, trusting that the AI understood the shared context \textit{\sffamily\textcolor{Bittersweet}{(P3, P5, P8, P12, P17)}}. In contrast, although the reactive AI also had access to the full conversation history, participants sometimes still explicitly name concepts or recap prior exchanges when sending reactive AI inquries, making interactions more effortful and less fluid \textit{\sffamily\textcolor{Bittersweet}{(P3, P4, P8, P9, P17)}}.

\subsection{User Acceptance on Stagnation-aware Proactive Agent}\label{subsec:intervention-timing}
Although our study shows that proactive AI supports better brainstorming result, most participants still preferred reactive AI \textit{\sffamily\textcolor{Bittersweet}{(13 out of 18 participants)}}. User interview revealed design challenges in making the stagnation-aware proactive AI more acceptable, particularly on making its intervention timing aligning more with human's judgment and balancing proactivity with sense of agency.

\begin{figure}
    \centering
    \includegraphics[width=0.5\linewidth]{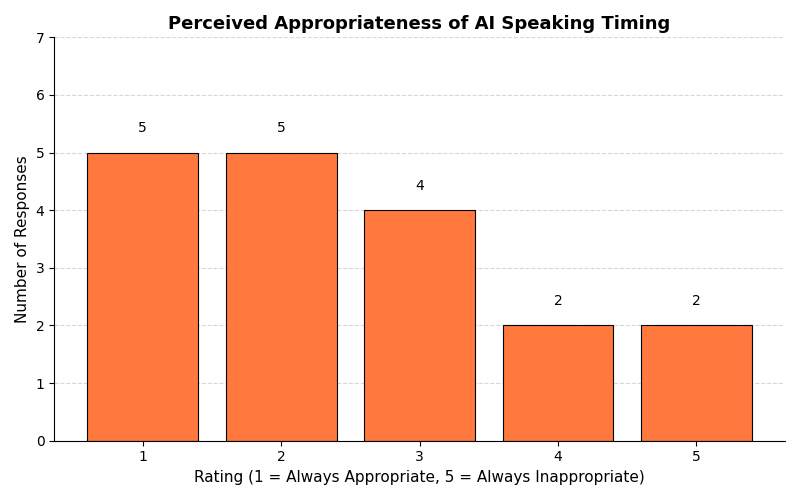}
    \caption{Distribution of participant ratings on the AI's speaking timing.
Lower scores indicate that participants perceived the AI as speaking at more appropriate times, while higher scores suggest perceived inappropriateness.}
    \label{fig: timing}
\end{figure}

\paragraph{\textbf{Participants’ preferences for intervention timing varied by conversational context.}}

As shown in Figure~\ref{fig: timing}, participants expressed mixed attitudes toward the timing of proactive AI interventions. While part of this variation may stem from the technical difficulty of using LLMs to infer intent from raw temporal signals such as message timestamps and intervals, post-study interviews revealed a more fundamental factor: participants’ expectations for appropriate timing were strongly shaped by the conversational context and stage of ideation.

During open-ended discussions or early-stage idea exploration, participants consistently preferred the agent to ``hold for few more rounds'' other than directly jumping in when the participants are slowing down \textit{\sffamily\textcolor{Bittersweet}{(P3, P4, P7, P9, P12, P13)}}. As \textit{\sffamily\textcolor{Bittersweet}{P12}} explained, ``We just started thinking and warming up, and I think I would eventually come up with those ideas without the AI’s help.'' In these moments, premature interventions were perceived as interrupting participants’ internal sensemaking and idea formation.

Notably, this preference for passivity extended even to periods of superficial personal experience sharing. Although proactive factual input could, in principle, help translate casual stories into more concrete ideas, participants often preferred the AI to remain silent during these exchanges \textit{\sffamily\textcolor{Bittersweet}{(P3, P12, P15)}}. Participants described such moments as socially and emotionally valuable, serving as an exploratory space before committing to problem-solving or critical analysis. Early AI interventions in these contexts were perceived as disruptive, as they curtailed the informal sense-making process that participants felt was necessary for new ideas to emerge organically \textit{\sffamily\textcolor{Bittersweet}{(P0, P1, P3, P8, P12)}}.

\paragraph{\textbf{Balancing proactivity and sense of agency is crucial for user satisfaction.}}

Even though proactive AI provided helpful input, participants preferred to decide when and how to involve it \textit{\sffamily\textcolor{Bittersweet}{(P1, P2, P3, P4, P7, P8, P12, P15)}}. This preference aligns with prior research showing that perceived control is a critical factor in user acceptance of intelligent systems \cite{houde_controlling_2025, houtti_observe_2025, bandyopadhyay_yeti_2025}. As \textit{\sffamily\textcolor{Bittersweet}{P6}} explained, ``With proactive AI, sometimes it interrupts even when I feel we’re doing fine.'' These intervention, even when well-intentioned to prevent potential stagnation, introduced moments of contribution hesitation and forced participants to reorient their thoughts, adding subtle friction to the creative process \textit{\sffamily\textcolor{Bittersweet}{(P1, P2, P6, P7, P10)}}. Some participants \textit{\sffamily\textcolor{Bittersweet}{(P1, P12, P16)}} express the frustration that they feel the proactive agent ``talks a lot'' and wishing have controls to turn it off.

\section{Discussion}
Our findings suggest that our stagnation-aware proactive agent can effectively improving brainstorming outcome by sustaining productivity, deepening discussion, and supporting interaction dynamics. However, the study also reveals limitations in user acceptance, primarily stemming from unexpected intervention timing and users’ perceived loss of control. In the following discussion, we reflect on these challenges in our system design and explore how proactive support can be better balanced with user agency.

\subsection{Separating AI Interventions from the Main Conversation Flow}

A recurring concern raised in post-study interviews was that proactive AI messages, when directly inserted into the shared chat stream, sometimes disrupted participants’ cognitive focus. One participant suggested that AI interventions would be easier to process if they were presented in a separate sidebar or auxiliary panel rather than interleaved with human messages. As the participant noted, this would allow them to ``selectively read the AI’s message when I feel like,'' instead of being forced to shift attention mid-thought.

This design suggestion highlights a key tension in proactive systems: while timely interventions can be helpful and informative on its own, they can also become intrusive when users are cognitively engaged in their own idea generation. By spatially separating AI output from the primary conversational channel, users may gain greater control over when and how they attend to AI suggestions. Such a design could also increase users’ tolerance for imperfect intervention timing, which remains a core challenge for the current stagnation detector. When AI messages are optional rather than interruptive, mistimed interventions may feel less disruptive and more supportive. Exploring alternative presentation strategies for proactive AI—such as side panels, collapsible suggestions, or notification-based cues—represents a promising direction for future work.

\subsection{Distinguishing Between Potential and Experienced Stagnation}

Our results also reveal a subtle but critical distinction between \emph{signals that may lead to stagnation} and \emph{stagnation as subjectively experienced by users}. While the current system is designed to detect early indicators such as knowledge gaps, superficial discussion, or repeated information, these signals do not always correspond to moments when participants themselves feel stuck. In several cases, proactive interventions triggered by these early signals were perceived as overly proactive, leading to frustration or a sense of reduced agency.

These situations often occurred when interaction dynamics remained healthy—participants were engaged, exchanging ideas, or socially aligning—even if the discussion had not yet deepened. For example, quickly listing keywords or sharing high-level thoughts may appear shallow from an external perspective but can function as an important exploratory phase for participants. Intervening too early in such moments risks disrupting this natural progression and imposing premature structure.

This suggests that rather than immediately acting on all detected stagnation-related signals, proactive agents may benefit from a more layered strategy. Instead of intervening at the first appearance of a potential risk factor, the agent could silently track and accumulate these signals, only stepping in once participants exhibit clearer signs of experienced stagnation—such as disengagement, prolonged silence, or explicit expressions of uncertainty. Such an approach could help balance proactive support with users’ desire for autonomy, preserving a sense of control while still addressing stagnation when it becomes salient.

Together, these insights underscore the importance of designing proactive agents that are not only sensitive to conversational signals, but also responsive to users’ subjective experience, cognitive load, and sense of agency. Addressing these challenges is essential for developing proactive AI systems that are both effective and socially acceptable in collaborative creative settings.

\section{Conclusion}

This paper examined how a \emph{stagnation-aware proactive AI agent} can support group brainstorming by detecting and mitigating idea stagnation in text-based collaboration. We conducted a formative study with 18 participants (9 pairs) brainstorming via Discord alongside a reactive LLM agent. By triangulating timestamped conversation logs with post-study interviews, we identified concrete behavioral signals of idea stagnation that persisted despite reactive support, including user uncertainty and misconceptions, prolonged silence, off-topic drift, and poor interaction dynamics. These findings informed a set of design guidelines for proactive intervention.

Building on this analysis, we implemented a stagnation-aware proactive agent using a multi-agent architecture that has a stagnation detector and a conversation generator. We then evaluated this proactive system in a second study with the same 18 participants and 9 groups, using comparable Discord-based, text-only brainstorming sessions. Compared to a reactive baseline, the proactive agent helped sustain productivity over time, increased idea novelty, and supported deeper discussion. Beyond outcome-level measures, our fine-grained conversation analysis reveals \emph{how} proactive interventions mitigated stagnation through analysis its impact on idea development and interaction dynamics.

At the same time, although proactive support improved objective brainstorming outcomes, participants reported low user satisfaction, largely driven by mistimed interventions and perceived loss of conversational control. We further discuss design possibilities to balance this issue.

Overall, this work contributes (1) an empirically grounded characterization of behavioral signals associated with idea stagnation in group brainstorming with reactive agent, (2) a concrete design and implementation of a stagnation-aware proactive AI agent, (3) a detailed analytical account of how stagnation-aware proactive interventions influence brainstorming outcome, idea development and interaction dynamics, and (4) discussion of current design challenge and future directions. We hope these insights inform future research on socially aware, mixed-initiative AI systems and inspire designs that better balance timely support with respect for users’ creative autonomy in collaborative settings.

\bibliographystyle{ACM-Reference-Format}
\bibliography{references}

\end{document}